%% file: paper.tex
\pdfoutput=1
\documentclass[copyright,creativecommons]{eptcs}
\providecommand{\event}{20th ACL2 Workshop (ACL2-2026)}

\usepackage{amsmath}
\usepackage{forest}
\usetikzlibrary{shapes.multipart}
\usepackage{iftex}
\expandafter\ifx\csname str_mdfive_hash:e\endcsname\relax
  \expandafter\long\expandafter\def\csname str_mdfive_hash:e\endcsname#1{\pdfmdfivesum{#1}}
\fi
\usepackage[cachedir=minted-cache,frozencache]{minted}
\makeatletter
\setminted{fontsize=\small,
           samepage,
           listparameters={\@beginparpenalty=\@highpenalty}}
\makeatother
\setmintedinline{fontsize=auto}
\fvset{bgcolorboxoverlap=0pt}
\usepackage{array}
\usepackage{pgfplots}
\pgfplotsset{compat=1.18}

\ifpdf
  \usepackage{underscore}
  \usepackage[T1]{fontenc}
\else
  \usepackage{breakurl}
\fi

\title{Treesets: Efficient Finite Sets with Unique Representations}
\author{Grant Jurgensen
\institute{Kestrel Institute}
\email{grant@kestrel.edu}
}

\newcommand{\titlerunning}{Treesets: Efficient Finite Sets with Unique Representations}
\newcommand{\authorrunning}{G. Jurgensen}

\hypersetup{
  bookmarksnumbered,
  hypertexnames=false,
  pdftitle    = {\titlerunning},
  pdfauthor   = {\authorrunning},
  pdfsubject  = {EPTCS},
  pdfkeywords = {
    Finite Sets,
    Finite Maps,
    Treaps,
    Data Structures,
    ACL2
  }
}

\newcommand{\citeman}[2]
  {\cite[\href{https://acl2.org/doc/?topic=#1}{\texttt{#2}}]
        {acl2-manual}}

\newcommand{\citecode}[2]
  {\cite[\href{https://github.com/acl2/acl2/tree/master/#1}{\texttt{#2}}]
        {acl2-code}}

\newcommand{\bookslink}[1]
  {\href{https://github.com/acl2/acl2/tree/master/#1}{\nolinkurl{#1}}}

\begin{document}
\maketitle

\newcommand{\lisp}[1]{\mintinline{acl2-lexer.py:ACL2Lexer}{#1}}

\input{abstract.tex}

\input{intro.tex}
\input{treaps.tex}
\input{implementation.tex}
\input{library.tex}
\input{iterators.tex}
\input{treemaps.tex}
\input{evaluation.tex}
\input{related.tex}
\input{conclusion.tex}

\section*{AI Use}

AI was used to draft certain definitions and theorems
in the \lisp{treeset} and \lisp{treemap} libraries.
All generated code was manually inspected by the author.

\bibliographystyle{eptcs}
\bibliography{bib}

\end{document}

%% file: abstract.tex
\begin{abstract}
Unique representations allow ACL2 users
to reason about data structures with ordinary equality
rather than weaker equivalence relations.
The \lisp{osets} library uses totally ordered lists
to uniquely model finite sets,
but this representation results in linear time for core primitives
like membership, insertion, and deletion.
We present the new \lisp{treeset} library,
an alternative representation of ordered finite sets
based on hash-ordered treaps.
Like \lisp{osets},
the data structure is purely functional with a unique representation,
while achieving expected logarithmic time
for the basic search and update primitives.
The core operations are functionally verified
and an isomorphism is established with \lisp{osets}.
Performance is supported empirically through benchmarking.
Finally, we implement and verify a bidirectional iterator over \lisp{treeset}s
based on zippers.
\end{abstract}

%% file: intro.tex
\section{Introduction}
\label{sec:intro}

It is often significantly more convenient to reason using true equality
as opposed to using weaker equivalence relations.
This is true across theorem provers,
but the difficulty is exacerbated by certain particulars of ACL2,
such as the lack of higher-order functions,
which prevents straightforward parameterization or composition
of equivalence relations.
Furthermore, there is no analogue to quotient types
as used by some other provers,
leaving unique representations as the only path forward.

Davis noted the same benefits of unique representations
in his introduction of the \lisp{osets} library~\cite{osets}.
In \lisp{osets}~\citeman{ACL2____STD_F2OSETS}{std/osets},
finite sets are represented
as lists whose elements strictly ascend
under ACL2's total order.
As a result of this choice,
the time complexity of basic operations
like \lisp{in}, \lisp{insert}, and \lisp{delete}
is necessarily linear.
Binary search trees (BSTs) are the obvious refinement of ordered lists,
but the most common self-balancing variants
are history-dependent.
Davis briefly suggests that a tree representation
would not be unique,\footnote{
Davis writes ``ordered lists provide a unique representation for each set,
so only the standard definition of equality is needed.
This advantage also holds over representations such as trees.''%
~\cite[Section~1]{osets}.}
and that this is a fundamental advantage of his fully ordered lists.
Indeed, there is a tension between uniqueness and efficiency.
Sundar and Tarjan show that maintaining a unique BST
with logarithmic depth
cannot avoid a linear number of rotations after an update
in the worst case~\cite{sundar-tarjan}.

We introduce the new \lisp{treeset} library
to build on the strengths of \lisp{osets}
while substantially improving performance.
We do so by implementing and verifying hash-ordered treaps~\cite{treaps},
a kind of BST which is expected to be balanced
while simultaneously imposing a unique representation.
The lower bound identified by Sundar and Tarjan is not defeated,
but the worst case becomes highly improbable
on sufficiently large trees
(see Section~\ref{sec:treaps}).

The \lisp{treeset} library provides a robust theory for finite sets.
It includes all the same primitive operators as \lisp{osets}
and comparable theorems.
It also features an isomorphism between the two representations,
making any theorems over \lisp{oset}s trivial to port to \lisp{treeset}s.
Like \lisp{osets}, it has an FTY~\citeman{ACL2____FTY}{FTY} type generator.
The library also provides iterator objects
which enable efficient bidirectional traversal over sets.

Finite sets generalize straightforwardly to finite maps.
The \lisp{omaps}~\citeman{OMAP____OMAPS}{std/omaps} library
implements this generalization
from \lisp{osets}.
Similarly, we introduce a \lisp{treemap} library
which generalizes from \lisp{treeset}.
We focus here on \lisp{treeset}s,
and relegate discussion of \lisp{treemap}s to a single section.

The remainder of the paper is organized as follows.
Section~\ref{sec:treaps} describes the fundamental data structure
underlying \lisp{treeset}s.
Section~\ref{sec:implementation} outlines the low-level implementation
and verification.
Section~\ref{sec:library} covers the higher-level details of the library
and the public interface.
Section~\ref{sec:iterators} describes an iterator object over \lisp{treeset}s
based on zippers.
In Section~\ref{sec:treemaps}, we discuss the generalization from sets to maps.
Finally, we present benchmarking results in Section~\ref{sec:evaluation}
and survey related work in Section~\ref{sec:related}
before concluding.

%% file: treaps.tex
\section{Hash-Ordered Treaps}
\label{sec:treaps}

The portmanteau of ``tree'' and ``heap'' gives us ``treap,''
a data structure which is simultaneously
a BST and a heap.
A treap involves two orders on its elements:
one order is used for the BST property
and the other is used for the heap property.
We will refer to the former as the ``BST order''
and the latter as the ``heap order.''
The choice between a min-heap and max-heap is inconsequential;
we arbitrarily choose to impose the max-heap property.

Unlike more well-known BST variants such as
red-black trees, AVL trees, etc.,
treaps naturally give rise to a unique representation
when both the BST order and heap order are total.
Furthermore, treaps are expected to be roughly balanced
when the two orders are largely uncorrelated.

A treap data structure forms the heart of our \lisp{treeset} library.
The BST property is enforced with respect to the familiar ACL2 total order,
\lisp{<<}~\citeman{ACL2_____C3_C3}{<{}<}~\cite{total-order}.
As a result, a \lisp{treeset} is not just a finite set,
but an \emph{ordered} finite set, just as an \lisp{oset} is,
and conversion of the former to the latter is just
an in-order traversal.
The heap order is based on a hash of the element.
Unless hashes collide,
one element is considered smaller than another
under the heap order
when its hash value is the smaller of the two.

For the purpose of example,
consider the set $\{\text{\lisp{1}}, \text{\lisp{2}}, \text{\lisp{3}}, \text{\lisp{4}}, \text{\lisp{5}}\}$.
The corresponding treap is shown in Figure~\ref{fig:treap}.
It is straightforward to see that the tree structure is determined
solely by the elements.
We start with the root ---
for the tree to respect the max-heap property,
the root element must be the one with the largest hash value,
in this case \lisp{4}.
Since the heap order is total, there cannot be ties
(we elaborate shortly on how we deal with hash collisions).
Then the remaining elements are partitioned
into those which are less than \lisp{4} according to the BST order,
and those which are greater.
The first partition forms the left subtree
and the second forms the right subtree.
We may then descend recursively to each subtree
to see that its root is likewise determined.

\newsavebox{\hashone}
\newsavebox{\hashtwo}
\newsavebox{\hashthree}
\newsavebox{\hashfour}
\newsavebox{\hashfive}
\begin{lrbox}{\hashone}%
\scriptsize\mintinline{acl2-lexer.py:ACL2Lexer}{#x2E90FB43}%
\end{lrbox}
\begin{lrbox}{\hashtwo}%
\scriptsize\mintinline{acl2-lexer.py:ACL2Lexer}{#xB6D3018E}%
\end{lrbox}
\begin{lrbox}{\hashthree}%
\scriptsize\mintinline{acl2-lexer.py:ACL2Lexer}{#x51C7A06B}%
\end{lrbox}
\begin{lrbox}{\hashfour}%
\scriptsize\mintinline{acl2-lexer.py:ACL2Lexer}{#xF2A47C19}%
\end{lrbox}
\begin{lrbox}{\hashfive}%
\scriptsize\mintinline{acl2-lexer.py:ACL2Lexer}{#x7C4A22D5}%
\end{lrbox}

\begin{figure}
  \centering
  \begin{forest}
    for tree={
      draw,
      rectangle split,
      rectangle split parts=2,
      inner sep=3pt,
      s sep=14pt,
      l sep=22pt,
      edge={->},
    }
    [{\usebox{\hashfour}\nodepart{two}\lisp{4}}
      [{\usebox{\hashtwo}\nodepart{two}\lisp{2}}
        [{\usebox{\hashone}\nodepart{two}\lisp{1}}]
        [{\usebox{\hashthree}\nodepart{two}\lisp{3}}]]
      [{\usebox{\hashfive}\nodepart{two}\lisp{5}}]]
  \end{forest}
  \caption[An example treap.]{%
    An example treap,
    representing the set $\{\text{\lisp{1}}, \text{\lisp{2}}, \text{\lisp{3}}, \text{\lisp{4}}, \text{\lisp{5}}\}$.
    The hexadecimal number at each node is the hash value;
    the other is the stored value.
    The hash values are purely illustrative;
    they do not correspond to the real \lisp{treeset} hash values.
  }
  \label{fig:treap}
\end{figure}
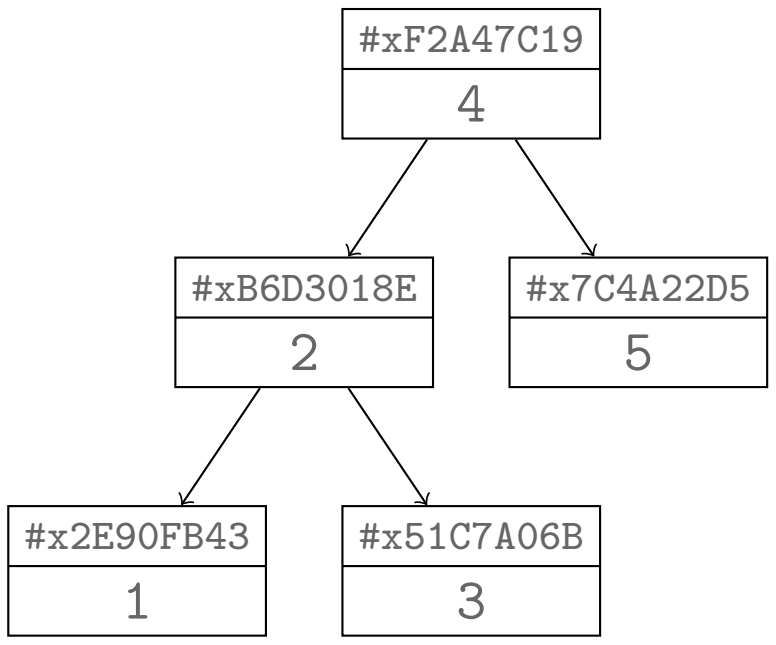

The treap in Figure~\ref{fig:treap} is suitably balanced,
but this was not guaranteed.
Imagine that the largest element, \lisp{5},
also had the largest hash,
and that the second-largest element, \lisp{4},
had the second-largest hash,
and so on.
If this were the case, the tree would be perfectly skewed.
Similarly, if at each step
the largest element had the smallest hash,
the tree would skew in the other direction.
This is the reason that the two orders
ought to be ``largely uncorrelated'':
tree balance is precisely tied to the extent
to which the two orders are correlated.
This is also the reason the heap order is hash-based.
Working backwards from our desired property,
our goal is for the heap order to appear ``random''
with respect to the BST order while still being deterministic.
Comparing hash values is the natural choice.
As previously mentioned, this order must be total,
and so we must ``resolve'' the order in the case that
two distinct objects have the same hash value.
Since hash collisions should be sufficiently rare
under a reasonable hash function,
we simply fall back to \lisp{<<} in this case.

Finally, we emphasize that balance is likely, not guaranteed.
One could deliberately construct a skewed tree
by searching out elements with the same hash,
or even elements where the hash just happens to grow with the values.
However, while the hash is deterministic,
we make the simplifying assumption
that hashes behave like random priorities.
As a result, each treap node has an expected depth
of $O(\log(n))$~\cite{treaps}.
This assumption is supported by benchmarks in Section~\ref{sec:evaluation}.
Complexities provided in later sections are
the expected complexities under this assumption.

%% file: implementation.tex
\section{Implementation and Verification}
\label{sec:implementation}

\subsection{The Hash Function}
\label{sec:impl-hash}

We define a simple hash function over the entire universe of ACL2 objects.
Logically, it consists of two components.
\begin{enumerate}
  \item The core hash algorithm which works over a byte list.
  \item Construction of said byte list from an arbitrary ACL2 object.
\end{enumerate}

In execution, we do not actually construct an explicit byte list;
the two steps are fused into a single walk over the ACL2 object.
But it is nonetheless useful to distinguish the two components logically,
and we do so explicitly in the ACL2 definition.\footnote{
This and subsequent ACL2 snippets are simplified
from their true form in the library
for the purpose of presentation.
In particular, we often elide hints
and rule classes.
}

For component 1, we currently implement
the Jenkins one-at-a-time algorithm~\cite{jenkins}.
This is a straightforward hash function
which is well-suited to single-byte streams.
Furthermore, benchmarking indicates that hashing represents
a small portion of runtime cost,
and the hash quality is sufficient for good tree balance
(see Section~\ref{sec:evaluation} for more detailed discussion).
No \lisp{treeset} proofs rely on any particulars of Jenkins,
and so any alternative hash function producing a 32-bit value
could be substituted in at a later date.\footnote{
Technically, the hash influences the shape of treaps
which may be observed by the end-user.
However, this breaking of the \lisp{treeset} abstraction
is discouraged,
and no rules in the library should reveal such
internal details.
}

\begin{minted}{acl2-lexer.py:ACL2Lexer}
(define jenkins (x)
  :returns (hash (unsigned-byte-p 32 hash))
  ;; `jenkins-bytes` is component 1; `to-bytes` is component 2.
  (mbe :logic (jenkins-bytes (to-bytes x))
       :exec (jenkins-finalize (jenkins-acc x 0))))
\end{minted}

For component 2, we walk over ACL2 objects in a manner
somewhat similar to the built-in \lisp{fchecksum-obj} function.
However, we depart from \lisp{fchecksum-obj}
so that this mapping to byte lists may be made injective.
Table~\ref{tab:serialization} gives a precise description of how
different objects are serialized by the \lisp{to-bytes} function.
First, each type gets its own (arbitrary) ``tag'' byte.
Then, we extract further bytes depending on the type.
For types such as \lisp{character}s or \lisp{symbol}s,
this is largely straightforward.
Other types are more complicated,
largely due to the need to delimit atoms.
For instance, \lisp{string}s need to begin with their length,
otherwise we would have no indication of when the string ends.
Note that each of the characters can be an arbitrary byte,
including any of the tag bytes.
Similarly, natural numbers can be arbitrary length.
In this case, we adopt the
Little Endian Base 128 (LEB128) encoding~\cite[Section~7.6]{leb128}
for natural numbers.
This divides a natural into 7-bit ``groups'',
where the eighth bit of each byte
is reserved to signal whether the number is done
(a \lisp{0} bit) or if it keeps going (a \lisp{1} bit).
Integers are mapped to naturals in a ``zigzag'' encoding.
I.e., \lisp{0} maps to \lisp{0}, \lisp{-1} to \lisp{1}, \lisp{1} to \lisp{2}, etc.

\newsavebox{\tagcons}
\newsavebox{\tagsymbol}
\newsavebox{\tagstring}
\newsavebox{\tagchar}
\newsavebox{\tagint}
\newsavebox{\tagrat}
\newsavebox{\tagcomplex}
\newsavebox{\tagbadatom}
\begin{lrbox}{\tagcons}%
\mintinline{acl2-lexer.py:ACL2Lexer}{#x70}%
\end{lrbox}
\begin{lrbox}{\tagsymbol}%
\mintinline{acl2-lexer.py:ACL2Lexer}{#x71}%
\end{lrbox}
\begin{lrbox}{\tagstring}%
\mintinline{acl2-lexer.py:ACL2Lexer}{#x72}%
\end{lrbox}
\begin{lrbox}{\tagchar}%
\mintinline{acl2-lexer.py:ACL2Lexer}{#x73}%
\end{lrbox}
\begin{lrbox}{\tagint}%
\mintinline{acl2-lexer.py:ACL2Lexer}{#x74}%
\end{lrbox}
\begin{lrbox}{\tagrat}%
\mintinline{acl2-lexer.py:ACL2Lexer}{#x75}%
\end{lrbox}
\begin{lrbox}{\tagcomplex}%
\mintinline{acl2-lexer.py:ACL2Lexer}{#x76}%
\end{lrbox}
\begin{lrbox}{\tagbadatom}%
\mintinline{acl2-lexer.py:ACL2Lexer}{#x77}%
\end{lrbox}
\newsavebox{\widesttype}
\begin{lrbox}{\widesttype}%
\lisp{character}%
\end{lrbox}

\begin{table}
  \centering
  \begin{tabular}{ll >{\raggedright\arraybackslash}%
    p{\dimexpr\textwidth-\wd\widesttype-\wd\tagcons-6\tabcolsep\relax}}
    \hline
    Type & Tag & Byte sequence \\
    \hline
    \lisp{cons}      & \usebox{\tagcons} &
    The serialization of the \lisp{car}
    followed by the serialization of the \lisp{cdr}.
    \\
    \lisp{symbol}    & \usebox{\tagsymbol} &
    The untagged serialization of the package name string
    followed by the untagged serialization of the symbol name string.
    \\
    \lisp{string}    & \usebox{\tagstring} &
    The LEB128-encoded string length
    followed by the bytes corresponding to each character, in order.
    \\
    \lisp{character} & \usebox{\tagchar} &
    The single byte obtained from \lisp{char-code}.
    \\
    \lisp{integer}   & \usebox{\tagint} &
    The LEB128-encoded natural
    obtained by zigzag-encoding the integer.
    \\
    \lisp{rational}  & \usebox{\tagrat} &
    The untagged serialization of the numerator
    followed by the LEB128-encoded denominator.
    \\
    \lisp{complex}   & \usebox{\tagcomplex} &
    The untagged serialization of the real part
    followed by the untagged serialization of the imaginary part.
    \\
    \lisp{bad-atom}  & \usebox{\tagbadatom} &
    No bytes are provided beyond the tag byte.
    \\
    \hline
  \end{tabular}
  \caption{
    Serialization scheme for ACL2 objects implemented by \lisp{to-bytes}.
    Each type gets a tag byte followed by some per-type serialization logic.
  }
  \label{tab:serialization}
\end{table}

We prove that this serialization
of ACL2 objects to byte lists
is prefix free,
i.e.\ no object's serialization is a prefix
of a different object's serialization.
From this, injectivity follows immediately.

\begin{minted}{acl2-lexer.py:ACL2Lexer}
;; `to-bytes` is prefix free.
(defruled append-of-to-bytes-equal
  (implies (and (no-bad-atoms-p x)
                (no-bad-atoms-p y))
           (equal (equal (append (to-bytes x) r1)
                         (append (to-bytes y) r2))
                  (and (equal x y)
                       (equal r1 r2)))))

(defrule to-bytes-injective
  (implies (and (no-bad-atoms-p x)
                (no-bad-atoms-p y))
           (equal (equal (to-bytes x) (to-bytes y))
                  (equal x y))))
\end{minted}

Injectivity is crucial for reducing the frequency of hash collisions.
Having proved this theorem, we can be certain that hash collisions
may only result from bad atoms
or from the core hash algorithm itself.

\subsection{Tree Structure and Invariants}

We begin by defining a simple tree structure without invariants.
We define a ``tree element,''
recognized by the \lisp{tree-element-p} predicate,
as a pair of some value and its hash.\footnote{
Since hash values are stored in the tree nodes,
a hash value only needs to be calculated during
element insertion.
For all other operations, the cached hash value is used.
}
We introduce a constructor, \lisp{tree-element},
and accessors \lisp{tree-element->val} and \lisp{tree-element->hash}.
Then, our basic tree type, recognized by \lisp{treep},
is a simple binary tree where each non-leaf node stores a tree element.
Non-empty tree nodes are constructed with \lisp{tree-node}
and fields are accessed with \lisp{tree->head}, \lisp{tree->left}, and \lisp{tree->right}.
Leaves are simply represented by \lisp{nil}.
Finally, \lisp{tree-fix} is a typical fixer~\cite{swords-davis-fty}.

Having characterized the basic structure,
we may now proceed to the invariants,
starting with the BST property.
Logically we define two helper functions
indicating that a tree is entirely smaller than or greater than some element.
The \lisp{bstp} predicate then checks that the tree is either empty,
or else both subtrees are BSTs,
the left subtree is entirely smaller than the root,
and the right subtree is entirely larger.

\begin{minted}{acl2-lexer.py:ACL2Lexer}
;; States that all elements of the tree are << x
(define <<-all-l ((tree treep) x)
  (or (tree-empty-p tree)
      (and (<< (tree-element->val (tree->head tree)) x)
           (<<-all-l (tree->left tree) x)
           (<<-all-l (tree->right tree) x))))

;; States that x is << all elements of the tree
(define <<-all-r (x (tree treep))
  (or (tree-empty-p tree)
      (and (<< x (tree-element->val (tree->head tree)))
           (<<-all-r x (tree->left tree))
           (<<-all-r x (tree->right tree)))))

(define bstp ((tree treep))
  (or (tree-empty-p tree)
      (mbe :logic (and (bstp (tree->left tree))
                       (bstp (tree->right tree))
                       (<<-all-l (tree->left tree)
                                 (tree-element->val (tree->head tree)))
                       (<<-all-r (tree-element->val (tree->head tree))
                                 (tree->right tree)))
           :exec (mv-let (bstp min max) (fast-bstp-nonempty tree)
                   (declare (ignore min max))
                   bstp))))
\end{minted}

In execution, \lisp{bstp} calls the more efficient \lisp{fast-bstp-nonempty}.
At each step, this function maintains
the minimum and maximum elements of the current tree,
and uses these to infer the \lisp{<<-all-l} and \lisp{<<-all-r}
properties in $O(kn)$ runtime,
where $k$ is the size of the elements and $n$ is the number of elements.

The second invariant, \lisp{heapp},
checks the max-heap constraint
over the \lisp{heap<} order.
The definition mirrors \lisp{bstp} closely,
except only one helper function needs to be defined: \lisp{heap<-all-l}.
This is because, unlike for \lisp{bstp},
\lisp{heapp} imposes the \emph{same} constraint on both the children.
(They must both be entirely \lisp{heap<} the head.)

\subsection{Treap Operations}

We implement and verify a variety of basic set operations for treaps.
These include membership, insertion, deletion,
union, intersection, and difference.
Here, we pick just one operation to discuss in detail:
treap union.

The algorithm is conceptually simple.
If either treap is empty, we return the other.
Otherwise, we take one of two symmetric actions
depending on which of the two treap heads is larger
with respect to \lisp{heap<}.
If the head of treap \lisp{x} is smaller
than the head of treap \lisp{y},
then we call \lisp{tree-split} (definition elided) on \lisp{x},
splitting it around the head of \lisp{y}.
We construct the new tree node with the head of \lisp{y}.
The left child is the recursive union
of the left half of the split and the left child of \lisp{y}.
The right child is the recursive union
of the right half of the split and the right child of \lisp{y}.
If the head of \lisp{x} was instead larger than or equal
to the head of \lisp{y},
we do the same but with the two treaps reversed.

\begin{minted}{acl2-lexer.py:ACL2Lexer}
(define tree-union ((x treep) (y treep))
  :returns (tree treep)
  (cond ((tree-empty-p x) (tree-fix y))
        ((tree-empty-p y) (tree-fix x))
        ;; `heap<` on the elements' values, reusing their cached hashes
        ((heap<-with-tree-element (tree->head x) (tree->head y))
         (mv-let (in left right)
                 (tree-split (tree-element->val (tree->head y)) x)
           (declare (ignore in))
           (tree-node (tree->head y)
                      (tree-union left (tree->left y))
                      (tree-union right (tree->right y)))))
        (t
         (mv-let (in left right)
                 (tree-split (tree-element->val (tree->head x)) y)
           (declare (ignore in))
           (tree-node (tree->head x)
                      (tree-union (tree->left x) left)
                      (tree-union (tree->right x) right)))))
  ;; Either `x` or `y` decreases at each step.
  :measure (+ (acl2-count x) (acl2-count y)))
\end{minted}

For this operation, and each other treap operation,
we prove that each treap invariant is preserved
and precisely characterize membership of the result.

\begin{minted}{acl2-lexer.py:ACL2Lexer}
(defrule bstp-of-tree-union-when-bstp
  (implies (and (bstp x) (bstp y))
           (bstp (tree-union x y))))

(defrule heapp-of-tree-union-when-heapp
  (implies (and (heapp x) (heapp y))
           (heapp (tree-union x y))))

(defrule tree-in-of-tree-union
  (equal (tree-in a (tree-union x y))
         (or (tree-in a x)
             (tree-in a y))))
\end{minted}

Each of the three proofs is completed by induction
by the scheme suggested by the recursive \lisp{tree-union} function.
The empty treap cases are obvious,
leaving us only with the two mirror \lisp{tree-split} cases.
For the \lisp{bstp} property,
we note that the left half returned by the \lisp{tree-split} function
is strictly less than the splitter (under \lisp{<<}, the BST order)
and the right half is strictly greater.
This combines with the fact that a \lisp{tree-union} only contains elements
from its two arguments.
Therefore, the constructed tree node is clearly \lisp{bstp}.
The \lisp{heapp} invariant depends on
our \lisp{heap<} comparison of the two tree heads.
It is sufficient to note that, at each step,
we pick the largest element (with respect to \lisp{heap<}) to be the head.
Finally, the membership property depends on the fact that
\lisp{tree-split} partitions the treap.

\subsection{Subset Antisymmetry}

In order to elevate theorems concerning treap membership
to theorems about treap equality,
we must prove that treaps do indeed have a unique representation,
as previously claimed informally.
This is equivalent to the claim that treap subset is antisymmetric
for well-formed treaps.

\begin{minted}{acl2-lexer.py:ACL2Lexer}
(defrule tree-subset-p-antisymmetry-weak
  (implies (and (treep x) (treep y)
                (bstp x) (bstp y)
                (heapp x) (heapp y)
                (tree-subset-p x y)
                (tree-subset-p y x))
           (equal x y)))
\end{minted}

This proof proceeds by simultaneous induction
on both the \lisp{x} and \lisp{y} treaps,
as suggested by the following induction scheme.

\begin{minted}{acl2-lexer.py:ACL2Lexer}
(define tree-bi-induct (x y)
  (or (tree-empty-p x)
      (tree-empty-p y)
      (let ((left  (tree-bi-induct (tree->left x)  (tree->left y)))
            (right (tree-bi-induct (tree->right x) (tree->right y))))
        (declare (ignore left right))
        nil)))
\end{minted}

From there the proof follows the informal justification.
The base cases are obvious.
At the inductive case,
we note that two treaps are equal when their components are equal,
i.e.\ their heads and their left/right children.
The heads are equal by the heap ordering.
If they were not equal, then one must be larger than the other.
By the subset hypothesis,
the larger of the two must be in the other treap as well.
This implies that the head of this treap is not maximal,
contradicting the \lisp{heapp} hypothesis.
Then, for each child, the inductive hypothesis tells us that
the left children are equal if they are well-formed and
are mutual subsets.
The same applies to the right children.
We use the existing fact that children of well-formed trees
are themselves well-formed.
The subset condition only requires that the trees be BSTs.
When one BST is a subset of the other,
and both have the same head,
we observe that
the left and right children of the former
are subsets of the left and right children of the latter, respectively.
These arguments are formalized by the following lemmas.

\begin{minted}{acl2-lexer.py:ACL2Lexer}
(defrule tree->head-when-tree-subset-p-tree-subset-p
  (implies (and (tree-subset-p x y)
                (tree-subset-p y x)
                (heapp x) (heapp y))
           (equal (tree-element->val (tree->head x))
                  (tree-element->val (tree->head y)))))
\end{minted}

\begin{minted}{acl2-lexer.py:ACL2Lexer}
(defrule tree-subset-p-of-children-when-same-head
  (implies (and (tree-subset-p x y)
                (bstp x) (bstp y)
                (equal (tree-element->val (tree->head x))
                       (tree-element->val (tree->head y))))
           (and (tree-subset-p (tree->left x) (tree->left y))
                (tree-subset-p (tree->right x) (tree->right y)))))
\end{minted}

To exploit our unique representation more directly,
we introduce an \lisp{extensionality} theorem
at the library level;
see Section~\ref{sec:extensionality}.

%% file: library.tex
\section{The Library}
\label{sec:library}

The user of the \lisp{treeset} library does not need to know anything
of the underlying implementation discussed in
Sections~\ref{sec:treaps} and \ref{sec:implementation}.
The ``tree'' in the name ``\lisp{treeset}''
is suggestive of some details
and implies a certain level of performance.
But in fact
we do not expose the tree structure through the ``public'' interface.
We go so far as to disable executable-counterpart
rules~\citeman{ACL2____EXECUTABLE-COUNTERPART}{executable-counterpart} and
suppress the generation of type prescription
rules~\citeman{ACL2____TYPE-PRESCRIPTION}{type-prescription}
which could threaten to leak implementation details
and break the abstraction.
The library user is encouraged to reason exclusively
over the primitive set operations.

These core operations are outlined in Table~\ref{tab:complexity},
along with their complexities. These include all \lisp{osets}
operations except for \lisp{set::tail}~\citeman{SET____TAIL}{set::tail}.
While this function does exist in the \lisp{treeset} library,
it is not efficient (it is simply the deletion of the \lisp{min})
and is not used for traversal.
Neither do we include the natural analogue,
i.e.\ accessors of the left and right subsets.
Such sets would be arbitrary,
and users would be burdened to match the forking recursion.
Instead, users are encouraged to use \lisp{treeset} iterators
(see Section~\ref{sec:iterators}).

Of the other operations,
\lisp{min} is the only one slower than the \lisp{osets} alternative
(\lisp{set::head}~\citeman{SET____HEAD}{set::head}).
For \lisp{osets}, this is the \lisp{car} of the list.
For a \lisp{treeset}, this is a walk down the left spine.
In compensation,
\lisp{treeset} \lisp{max} is equally accessible,
while the \lisp{osets} equivalent would require a full
traversal over the entire list.

\begin{table}
  \centering
  \begin{tabular}{lll}
    \hline
    Operation & \lisp{osets} & \lisp{treeset} \\
    \hline
    \lisp{setp}        & $O(kn)$     & $O(kn)$          \\
    \lisp{emptyp}      & $O(1)$      & $O(1)$           \\
    \lisp{in}          & $O(kn)$     & $O(k\log(n))$    \\
    \lisp{insert}      & $O(kn)$     & $O(k\log(n))$    \\
    \lisp{delete}      & $O(kn)$     & $O(k\log(n))$    \\
    \lisp{min}         & $O(1)$      & $O(\log(n))$     \\
    \lisp{max}         & $O(n)$      & $O(\log(n))$     \\
    \lisp{subset}      & $O(k(n+m))$ & $O(km\log(n/m+1))$ \\
    \lisp{union}       & $O(k(n+m))$ & $O(km\log(n/m+1))$ \\
    \lisp{intersect}   & $O(k(n+m))$ & $O(km\log(n/m+1))$ \\
    \lisp{diff}        & $O(k(n+m))$ & $O(km\log(n/m+1))$ \\
    \lisp{cardinality} & $O(n)$      & $O(n)$           \\
    \lisp{to-oset}     & ---         & $O(n)$           \\
    \lisp{from-oset}   & ---         & $O(kn)$          \\
    \hline
  \end{tabular}
  \caption[]{
    Primitive \lisp{treeset} operations and their complexities,
    along with the complexities of the corresponding \lisp{osets} operation.
    $k$ is the size of elements, and $n$ and $m$ are the sizes of the sets,
    where $m \leq n$.
    Note that the \lisp{min} operation for \lisp{osets} is \lisp{set::head}.
    The \lisp{max} operation is not included in the \lisp{osets} library,
    but if it were, it would have the listed complexity.
    \lisp{treeset} complexities are expected bounds
    (see Section~\ref{sec:treaps}).
    Those for \lisp{union}, \lisp{intersect}, and \lisp{diff}
    follow from the analysis of Blelloch and Reid-Miller~\cite{blelloch-reid-miller};
    \lisp{subset} follows the same recursion as \lisp{diff}
    without building a result.
  }
  \label{tab:complexity}
\end{table}

\subsection{Extensionality}
\label{sec:extensionality}

Equalities on \lisp{treeset}s are proved by reduction
to membership of arbitrary elements.
This reflects the same strategy achieved by \lisp{osets}
through its combination of ``double containment''%
~\citeman{SET____DOUBLE-CONTAINMENT}{double-containment}
and ``pick-a-point strategy''%
~\citeman{SET____PICK-A-POINT-SUBSET-STRATEGY}{pick-a-point-subset-strategy}.
The former is subset antisymmetry,
and the latter reflects subset statements into
membership statements
using computed hints
and functional instantiation.
The \lisp{treeset} strategy is more direct
and does not require introducing subset statements.
It is a regular rewrite rule, stated as follows.

\begin{minted}{acl2-lexer.py:ACL2Lexer}
(defruled extensionality
  (implies (and (setp x) (setp y))
           (equal (equal x y)
                  (let ((arbitrary-elem (ext-equal-witness x y)))
                    (equal (in arbitrary-elem x)
                           (in arbitrary-elem y))))))
\end{minted}

The variable \lisp{arbitrary-elem} is bound to the witness
of the following Skolem function.

\begin{minted}{acl2-lexer.py:ACL2Lexer}
(define-sk ext-equal (x y)
  (forall (elem)
    (equal (in elem x)
           (in elem y)))
  :skolem-name ext-equal-witness)
\end{minted}

This introduces \lisp{ext-equal-witness} as a function constrained
to choose an element such that this equality is \emph{false},
if such an element exists.
This is why it is able to act as our ``arbitrary element.''
\lisp{ext-equal-witness} produces an element on which
\lisp{x} and \lisp{y} agree on membership
\emph{exactly} when \lisp{x} and \lisp{y} are equal
(under their set interpretations).

\subsection{Isomorphism to \lisp{osets}}
\label{sec:iso}

The \lisp{to-oset} and \lisp{from-oset} conversions
establish an isomorphism between the two representations.
The composition of the two conversions is rewritten to the relevant fixer
(\lisp{fix} is the \lisp{treeset} fixer, and \lisp{sfix} is the \lisp{oset} fixer).
\begin{minted}{acl2-lexer.py:ACL2Lexer}
(defrule from-oset-of-to-oset
  (equal (from-oset (to-oset set))
         (fix set)))

(defrule to-oset-of-from-oset
  (equal (to-oset (from-oset oset))
         (sfix oset)))
\end{minted}

For each operation, we provide rules which ``push'' conversions
to the leaves if desired, reflecting a \lisp{treeset} operation
into an \lisp{osets} operation, or vice versa.
For instance, for set difference, we have the following.

\begin{minted}{acl2-lexer.py:ACL2Lexer}
(defrule to-oset-of-diff
  (equal (to-oset (diff x y))
         (set::difference (to-oset x) (to-oset y))))

(defrule from-oset-of-oset-difference
  (equal (from-oset (set::difference x y))
         (diff (from-oset x) (from-oset y))))
\end{minted}

We collect such rules into two named
rulesets~\citeman{ACL2____RULESETS}{rulesets}:
\lisp{to-oset-theory} and \lisp{from-oset-theory}.
The former includes rules which rewrite \lisp{treeset}s into \lisp{oset}s,
and vice versa for the latter.
These theories make it trivial to transfer theorems about \lisp{osets}
to the \lisp{treeset} library.
Indeed, rather than prove set properties from scratch,
we occasionally ``port'' the corresponding \lisp{osets} theorem.
For instance, consider the following theorem about the cardinality of
set difference.

\begin{minted}{acl2-lexer.py:ACL2Lexer}
(defrule cardinality-of-diff
  (equal (cardinality (diff x y))
         (- (cardinality x)
            (cardinality (intersect x y))))
  :enable to-oset-theory
  :disable from-oset-theory)
\end{minted}

Note that we must disable \lisp{from-oset-theory}
in addition to enabling \lisp{to-oset-theory}.
The ambient theory includes rules that resist aggressive rewriting
toward one representation.
Such ambient rules are included in one of the two theories,
and thus disabled with the ruleset.

\subsection{FTY Integration}

We introduce the \lisp{deftreeset} FTY type generator
to facilitate definition of ``typed'' \lisp{treeset}s,
i.e.\ \lisp{treeset}s whose elements are all recognized by some
predicate.
This includes mutually recursive type definitions,
defined in an FTY \lisp{deftypes}~\citeman{FTY____DEFTYPES}{deftypes} clique.
The generator introduces proofs of the obvious typed set lemmas,
largely through functional instantiation.

%% file: iterators.tex
\section{Iterators and Zippers}
\label{sec:iterators}

The \lisp{osets} library allows straightforward traversal
from smallest to largest element
via the \lisp{set::head} and \lisp{set::tail} primitives.
These are the \lisp{car} and \lisp{cdr} of a well-formed oset.
The natural analogue in the \lisp{treeset} domain would be
a ``head'' function returning the value of the head of the tree
and ``left'' and ``right'' functions returning the left and right subsets.
However, there would be multiple issues with providing such functions.
First, it does not immediately provide the set elements in a reasonable order.
Users would need to recreate an in-order traversal themselves.
Second, it leaks too much of the underlying implementation.
Consumers of the \lisp{treeset} library should be able to
easily port their finite set definitions
to other finite set libraries.
A tree-based traversal would work against that goal.

Logically, users already have sufficient means to traverse the set.
A set may be traversed in order by picking out the minimum element,
then deleting the minimum and recursing on that new set.
Or, it may be traversed in reverse order by picking out the maximum.
However, this is not efficient.
Each deletion is $O(k \log(n))$,
so a full traversal becomes $O(kn \log(n))$,
when a traversal should be possible in $O(n)$.
A user might instead call \lisp{to-oset}
and iterate over the resulting \lisp{oset}.
This would be linear, but a user would pay the full conversion cost
even if they are able to exit early from the iteration.

Our solution is to provide iterator objects for bidirectional traversal,
based on Huet's ``zippers''~\cite{zipper},
enabling $O(n)$ traversal in which an early exit
avoids the cost of unvisited elements.
The basic idea is to produce a variation of our treaps
which still represents a set of elements,
but where one element is currently ``in focus''.
The focused element, representing the position of our iterator,
ought to be immediately accessible,
and we ought to be able to move the focus.
This is precisely what is provided by zippers.

Concretely, the zipper of our treap data structure is a pair.
The first value is the focused subtree
(the root of which we consider to be the focused element).
The second value is a ``path'' from the focus back up to the root.
Figure~\ref{fig:zipper} shows an example zipper under two different perspectives.
Note that a zipper focus can easily be moved one step in any direction.
Moving down either left or right replaces the focus with the appropriate child
and adds one step to the path,
while moving up involves popping an element off the path
and ``plugging'' the focus into the missing child slot.
Moving the focus all the way up to the root
provides us with the original treap.

\definecolor{zipaccent}{HTML}{0072B2}
\tikzset{
  zipnode/.style={draw, inner sep=2pt, minimum width=5mm, font=\small},
  zipfocus/.style={draw=zipaccent, line width=1pt},
  zipchild/.style={-, black!50},
  zippath/.style={->, zipaccent, line width=1pt},
  ziplbl/.style={font=\scriptsize, text=zipaccent},
}

\begin{figure}[!ht]
  \centering
  \begin{tikzpicture}[xscale=0.86, yscale=0.92]
    \node[zipnode]            (a1) at (-3.4,-2.1)  {\lisp{1}};
    \node[zipnode]            (a2) at (-2.55,-1.05){\lisp{2}};
    \node[zipnode]            (a3) at (-1.7,-3.15) {\lisp{3}};
    \node[zipnode, zipfocus]  (a4) at (-0.85,-2.1) {\lisp{4}};
    \node[zipnode]            (a5) at (0,-3.15)    {\lisp{5}};
    \node[zipnode]            (a6) at (0.85,0)     {\lisp{6}};
    \node[zipnode]            (a7) at (1.7,-2.1)   {\lisp{7}};
    \node[zipnode]            (a8) at (2.55,-1.05) {\lisp{8}};
    \node[zipnode]            (a9) at (3.4,-2.1)   {\lisp{9}};
    \draw[zipchild] (a6) -- (a8); \draw[zipchild] (a2) -- (a1);
    \draw[zipchild] (a4) -- (a3); \draw[zipchild] (a4) -- (a5);
    \draw[zipchild] (a8) -- (a7); \draw[zipchild] (a8) -- (a9);
    \draw[zippath]  (a4) -- (a2); \draw[zippath]  (a2) -- (a6);
    \node[ziplbl] at (-0.85,-1.55) {focus};

    \node[zipnode, zipfocus] (b4) at (6.9,-0.9)  {\lisp{4}};
    \node[zipnode]           (b3) at (6.1,-2.1)  {\lisp{3}};
    \node[zipnode]           (b5) at (7.7,-2.1)  {\lisp{5}};
    \node[zipnode]           (b2) at (9.6,-0.9)  {\lisp{2}};
    \node[zipnode]           (b1) at (8.9,-2.1)  {\lisp{1}};
    \node[zipnode]           (b6) at (11.4,-0.9) {\lisp{6}};
    \node[zipnode]           (b8) at (12.2,-2.1) {\lisp{8}};
    \node[zipnode]           (b7) at (11.7,-3.3) {\lisp{7}};
    \node[zipnode]           (b9) at (12.7,-3.3) {\lisp{9}};
    \draw[zipchild] (b4) -- (b3); \draw[zipchild] (b4) -- (b5);
    \draw[zipchild] (b2) -- (b1);
    \draw[zipchild] (b6) -- (b8);
    \draw[zipchild] (b8) -- (b7); \draw[zipchild] (b8) -- (b9);
    \draw[zippath]  (b4) -- (b2); \draw[zippath]  (b2) -- (b6);
    \node[ziplbl] at (6.9,-0.35) {focus};
  \end{tikzpicture}
  \caption[]{
    Two views of the same zipper.
    Both focus on the element \lisp{4}
    of a treap with elements \lisp{1} through \lisp{9}.
    On the left, the focus and path are viewed ``overlaid''
    on the original tree.
    On the right, we pull the tree apart,
    reflecting closer the true underlying shape
    of the zipper data structure.
    The focus becomes the effective root,
    and the rightward arrows represent traversal up the path,
    whose frames each hold an incomplete fragment of the original tree.
  }
  \label{fig:zipper}
\end{figure}
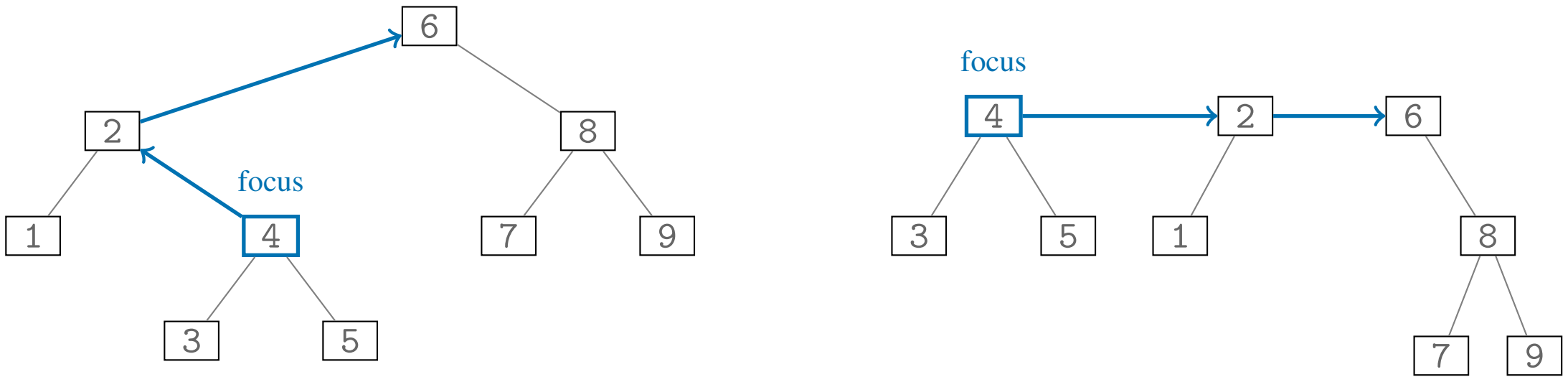

We make one divergence from a standard tree zipper.
In addition to the focus and path,
we also store two numbers:
the number of ``lefts'' and the number of ``rights'' in the path.
Note that each step of the path records whether the path
continues through the left or right child.
The number of lefts is thus the number of times
a step in the path has gone left,
and the number of rights is the number of times
a step has gone right.
They sum to the length of the path,
and could be computed fresh from a walk up the path.
However, we store their values as a cheap signal
to indicate that we have reached the minimum or maximum element
of the treap.
When the focus has no left child
it is the treap minimum exactly when the number of rights is $0$.
Likewise,
when the focus has no right child,
it is the maximum when the number of lefts is $0$.

We then define a \lisp{treeset} iterator to be one of:
\begin{enumerate}
  \item A zipper of a well-formed treap (i.e.\ a \lisp{treeset})
    with a non-empty focus.
  \item A special atom denoting the position before the beginning of the set,
    paired with the \lisp{treeset}.
  \item A special atom denoting the position after the end of the set,
    paired with the \lisp{treeset}.
\end{enumerate}

Zippers allow arbitrary movement over the original data structure.
However, our iterators only provide primitives
to take one step forward or one step backward
along an in-order traversal.
Any other traversal would break the ordered finite set abstraction.
Of course, any single step along an in-order traversal
may take $O(\log(n))$ time,
but the amortized cost is $O(1)$ per step.
The number of lefts and number of rights then allow us
to check in constant time whether we are at (and not beyond) either extremum.

Like \lisp{treeset}s themselves, a \lisp{treeset} iterator is unique.
That is, two iterators are equal
exactly when they represent the same position in the same \lisp{treeset}.
The proof sketch is straightforward.
The two positions beyond either end are obvious.
For a real zipper with a focus, we note that an element occurs
in exactly one place in the treap,
and therefore must have a unique path.
The full theorem statement is as follows.

\begin{minted}{acl2-lexer.py:ACL2Lexer}
(defruled equal-of-iters
  (implies (and (iterp iter1)
                (iterp iter2))
           (equal (equal iter1 iter2)
                  (and (equal (from-iter iter1) (from-iter iter2))
                       (or (and (before-firstp iter1) (before-firstp iter2))
                           (and (after-lastp iter1) (after-lastp iter2))
                           (and (has-valuep iter1)
                                (has-valuep iter2)
                                (equal (value iter1) (value iter2))))))))
\end{minted}

The full list of iterator operations is provided in Table~\ref{tab:iterator}.
Note that neither direction of traversal is privileged.
An iterator may be constructed to start from either the beginning or the end,
and we provide the two measures \lisp{nexts} and \lisp{prevs}
which count the number of remaining elements in both directions.

\begin{table}
  \centering
  \begin{tabular}{ll@{\qquad\qquad}ll}
    \hline
    Operation & Complexity & Operation & Complexity \\
    \hline
    \lisp{iterp}     & $O(kn)$      & \lisp{before-firstp} & $O(1)$       \\
    \lisp{iter-min}  & $O(\log(n))$ & \lisp{after-lastp}   & $O(1)$       \\
    \lisp{iter-max}  & $O(\log(n))$ & \lisp{has-valuep}    & $O(1)$       \\
    \lisp{value}     & $O(1)$       & \lisp{before}        & $O(\log(n))$ \\
    \lisp{next}      & $O(1)$       & \lisp{after}         & $O(\log(n))$ \\
    \lisp{prev}      & $O(1)$       & \lisp{nexts}         & $O(n)$       \\
    \lisp{from-iter} & $O(\log(n))$ & \lisp{prevs}         & $O(n)$       \\
    \hline
  \end{tabular}
  \caption[]{
    Primitive operations on \lisp{treeset} iterators and their complexities.
    $k$ is the size of elements, and $n$ is the size of the set.
    Note that complexities for \lisp{next} and \lisp{prev} are the amortized
    cost on single-threaded usage.
    A single step may take $O(\log(n))$.
    As before, these are expected bounds.
  }
  \label{tab:iterator}
\end{table}

We also provide sufficient theorems relating iterators to \lisp{treeset}s.
Most crucial are the \lisp{from-iter}, \lisp{before}, and \lisp{after} operations.
The first is the \lisp{treeset} represented by the iterator
with no regard for the focus.
Then \lisp{before} is the subset of all elements prior to
(i.e.\ \lisp{<<}) the current \lisp{value},
and \lisp{after} is the subset of all elements after.
The following theorems capture how the three sets are
affected by \lisp{next}.
There are symmetric theorems for \lisp{prev}.

\begin{minted}{acl2-lexer.py:ACL2Lexer}
(defrule from-iter-of-next
  (equal (from-iter (next iter))
         (from-iter iter)))

(defrule before-of-next
  (implies (has-valuep iter)
           (equal (before (next iter))
                  (insert (value iter) (before iter)))))
\end{minted}
\begin{minted}{acl2-lexer.py:ACL2Lexer}
(defrule after-of-next-when-has-valuep
  (implies (has-valuep iter)
           (equal (after (next iter))
                  (delete (min (after iter)) (after iter)))))
\end{minted}

We conclude with an example demonstrating the use of iterators.
Say we wish to define a function that checks
if any element in the set is even under \lisp{nfix},
short-circuiting on the first such element.
We first define the iterator version,
then connect this back to \lisp{treeset}s,
using the iterator only for efficient execution.

\begin{minted}{acl2-lexer.py:ACL2Lexer}
(define iter-any-evenp ((iter iterp))
  (and (has-valuep iter)
       (or (evenp (nfix (value iter)))
           (iter-any-evenp (next iter))))
  :measure (nexts iter))

(define any-evenp ((set setp))
  (mbe :logic (and (not (emptyp set))
                   (or (evenp (nfix (min set)))
                       (any-evenp (delete (min set) set))))
       :exec (iter-any-evenp (iter-min set)))
  :measure (cardinality set)
  :verify-guards nil ;; Verified below
  ///

  (defrule iter-any-evenp-becomes-any-evenp
    (equal (iter-any-evenp iter)
           (and (has-valuep iter)
                (or (evenp (nfix (value iter)))
                    (any-evenp (after iter)))))
    :induct t
    :enable (iter-any-evenp any-evenp))

  (verify-guards any-evenp))
\end{minted}

%% file: treemaps.tex
\section{Treemaps}
\label{sec:treemaps}

The \lisp{treemap} library is a straightforward generalization of \lisp{treeset}
from finite sets to finite maps.
Instead of each tree node storing a single element,
it stores a key-value pair.
The \lisp{bstp} and \lisp{heapp} invariants apply only to the key;
the value is unconstrained.

The core operations are provided in Table~\ref{tab:treemap-complexity}.
Note that the interface diverges
from \lisp{omap}s and \lisp{alist}s in one major way.
The latter two both use an \lisp{assoc} function
to look up keys in the map,
which returns either \lisp{nil}, if no such key exists,
or else a \lisp{cons} of the key and value.
This is awkward as a logical primitive,
since for the purpose of a lookup
we only care about the value.
Therefore, we define the \lisp{treemap} \lisp{lookup} function
to return just the value,
or else some default value if the key does not exist.
The default is typically \lisp{nil},
but may be given explicitly with a keyword argument,
i.e.\ \lisp{(lookup key map :default default)}.

\begin{table}
  \centering
  \begin{tabular}{ll@{\qquad\qquad}ll}
    \hline
    Operation & Complexity & Operation & Complexity \\
    \hline
    \lisp{emptyp} & $O(1)$        & \lisp{mapp}      & $O(kn)$          \\
    \lisp{in}     & $O(k\log(n))$ & \lisp{size}      & $O(n)$           \\
    \lisp{lookup} & $O(k\log(n))$ & \lisp{keys}      & $O(n)$           \\
    \lisp{update} & $O(k\log(n))$ & \lisp{values}    & $O(kn\log(n))$   \\
    \lisp{delete} & $O(k\log(n))$ & \lisp{submap}    & $O(km\log(n/m+1))$ \\
    \lisp{min}    & $O(\log(n))$  & \lisp{update*}   & $O(km\log(n/m+1))$ \\
    \lisp{max}    & $O(\log(n))$  & \lisp{restrict}  & $O(km\log(n/m+1))$ \\
                  &               & \lisp{to-omap}   & $O(n)$           \\
                  &               & \lisp{from-omap} & $O(kn)$          \\
    \hline
  \end{tabular}
  \caption[]{
    Primitive \lisp{treemap} operations and their complexities.
    $k$ is the size of keys, and $n$ and $m$ are the sizes of the maps,
    where $m \leq n$.
  }
  \label{tab:treemap-complexity}
\end{table}

Another difference from \lisp{omap}s and plain \lisp{alist}s
is that we choose to normalize on the key set as much as possible.
Logically, to say that a key is bound under the map,
we say \lisp{(treeset::in key (keys map))}.
Similarly, the size of a map is always rewritten to
\lisp{(treeset::cardinality (keys map))}.
These rules allow us to reuse as much \lisp{treeset}
machinery as possible.

\newsavebox{\altextequal}
\begin{lrbox}{\altextequal}
\begin{minipage}{\dimexpr\textwidth-1.5em\relax}
\begin{minted}[fontsize=\footnotesize]{acl2-lexer.py:ACL2Lexer}
(define-sk ext-equal (x y)
  (forall (key)
    (and (equal (treeset::in key (keys x)) (treeset::in key (keys y)))
         (equal (lookup key x) (lookup key y))))
  :skolem-name ext-equal-witness)
\end{minted}
\end{minipage}
\end{lrbox}

Similar to \lisp{treeset}, we provide an isomorphism to \lisp{omaps}
and FTY integration via the \lisp{deftreemap} type generator.
Extensionality is similar as well,
but is of course defined in terms of \lisp{lookup} instead of \lisp{in}.
Note that it is not sufficient to state
that the \lisp{lookup} results are the same,
since one might be a valid lookup and the other might
return the default for an unbound key.
Therefore, we must quantify over the default value
in addition to the key.

\begin{minted}{acl2-lexer.py:ACL2Lexer}
(define-sk ext-equal (x y)
  (forall (key default)
    (equal (lookup key x :default default)
           (lookup key y :default default)))
  :skolem-name ext-equal-witness)

(defruled extensionality
  (implies (and (mapp x) (mapp y))
           (equal (equal x y)
                  (mv-let (arbitrary-key default)
                          (ext-equal-witness x y)
                    (equal (lookup arbitrary-key x :default default)
                           (lookup arbitrary-key y :default default))))))
\end{minted}

%% file: evaluation.tex
\section{Evaluation}
\label{sec:evaluation}

The functional properties of \lisp{treeset}s are formally verified.
The complexities of these operations are not.
Instead, we benchmark \lisp{in} and \lisp{insert} over sets
of various sizes.
The former directly reflects the expected node depth
assumed by the complexity bounds,
and the latter involves the same treap traversal
but with the additional overhead of hashing.

Benchmarking was performed in a raw lisp harness.
The harness begins by generating all the random data we will use.
Here, we show results from sets built from random unsigned \lisp{fixnum}s.
We then build the \lisp{oset}s and \lisp{treeset}s from the random data
and set aside our test values.
We chunk the repetition of operations into rounds,
where each round is long enough for sufficient timer precision.
A full garbage collection is run before each round.
We run three warmup rounds and discard the results,
then thirty genuine rounds.
The reported values are the medians across the rounds.
Results for the \lisp{in} and \lisp{insert} operations
are shown in Figure~\ref{fig:scaling}.

\definecolor{treesetcolor}{HTML}{0072B2}
\definecolor{osetcolor}{HTML}{D55E00}
\definecolor{treesetcolor2}{HTML}{009E73}

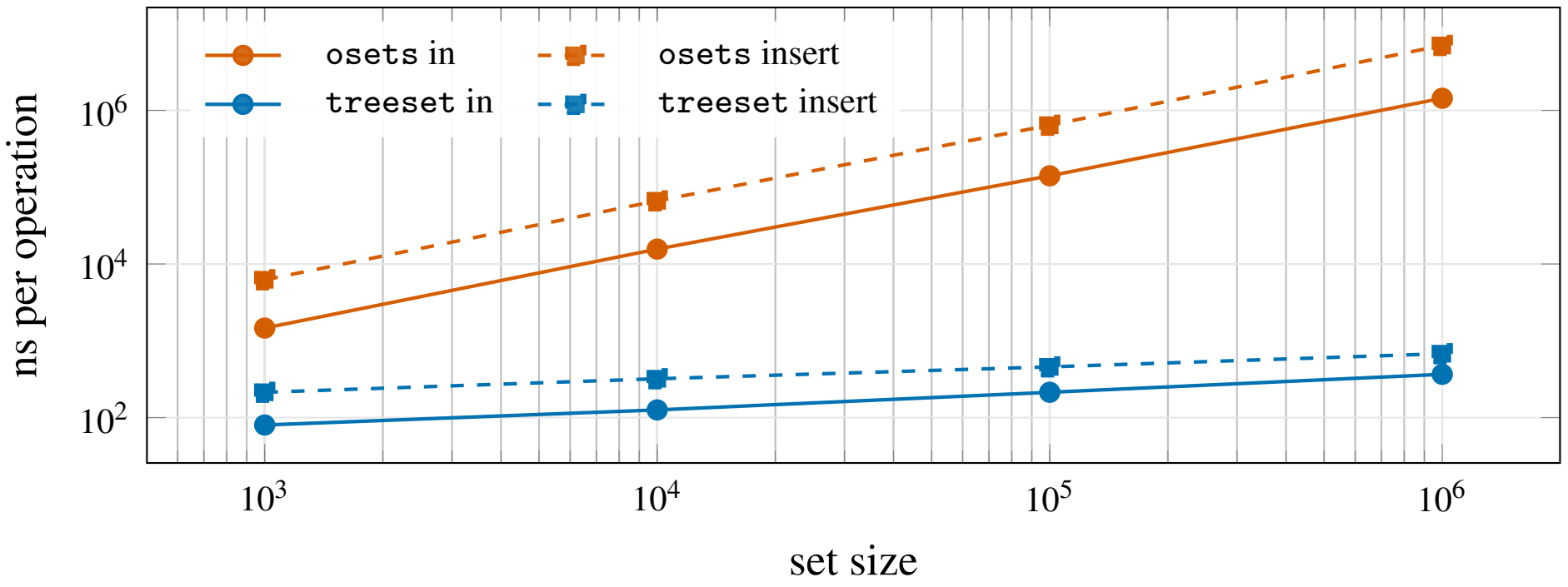
\begin{figure}
  \centering
  \begin{tikzpicture}
    \begin{axis}[
        width=0.8\textwidth, height=5.2cm,
        xmode=log, ymode=log, log basis x=10,
        xlabel={set size}, ylabel={ns per operation},
        legend pos=north west, legend cell align=left, legend columns=2,
        legend style={font=\scriptsize, draw=none,
                      fill=white, fill opacity=0.9, text opacity=1,
                      column sep=0.7em, inner xsep=3pt, inner ysep=2pt},
        grid=both, major grid style={black!10},
        tick label style={font=\scriptsize}, label style={font=\small},
      ]
      \addplot [osetcolor, mark=*, thick]
        table [x=n, y=osetIn]        {data/fig-scaling.csv};
      \addplot [osetcolor, mark=square*, dashed, thick]
        table [x=n, y=osetInsert]    {data/fig-scaling.csv};
      \addplot [treesetcolor, mark=*, thick]
        table [x=n, y=treesetIn]     {data/fig-scaling.csv};
      \addplot [treesetcolor, mark=square*, dashed, thick]
        table [x=n, y=treesetInsert] {data/fig-scaling.csv};
      \legend{\texttt{osets} in, \texttt{osets} insert,
              \texttt{treeset} in, \texttt{treeset} insert}
    \end{axis}
  \end{tikzpicture}
  \caption{
    Median time to perform \lisp{in} and \lisp{insert} operations
    for both \lisp{oset}s and \lisp{treeset}s.
    Arguments to each operation were chosen with a
    50\% likelihood that they were in the set.
  }
  \label{fig:scaling}
\end{figure}

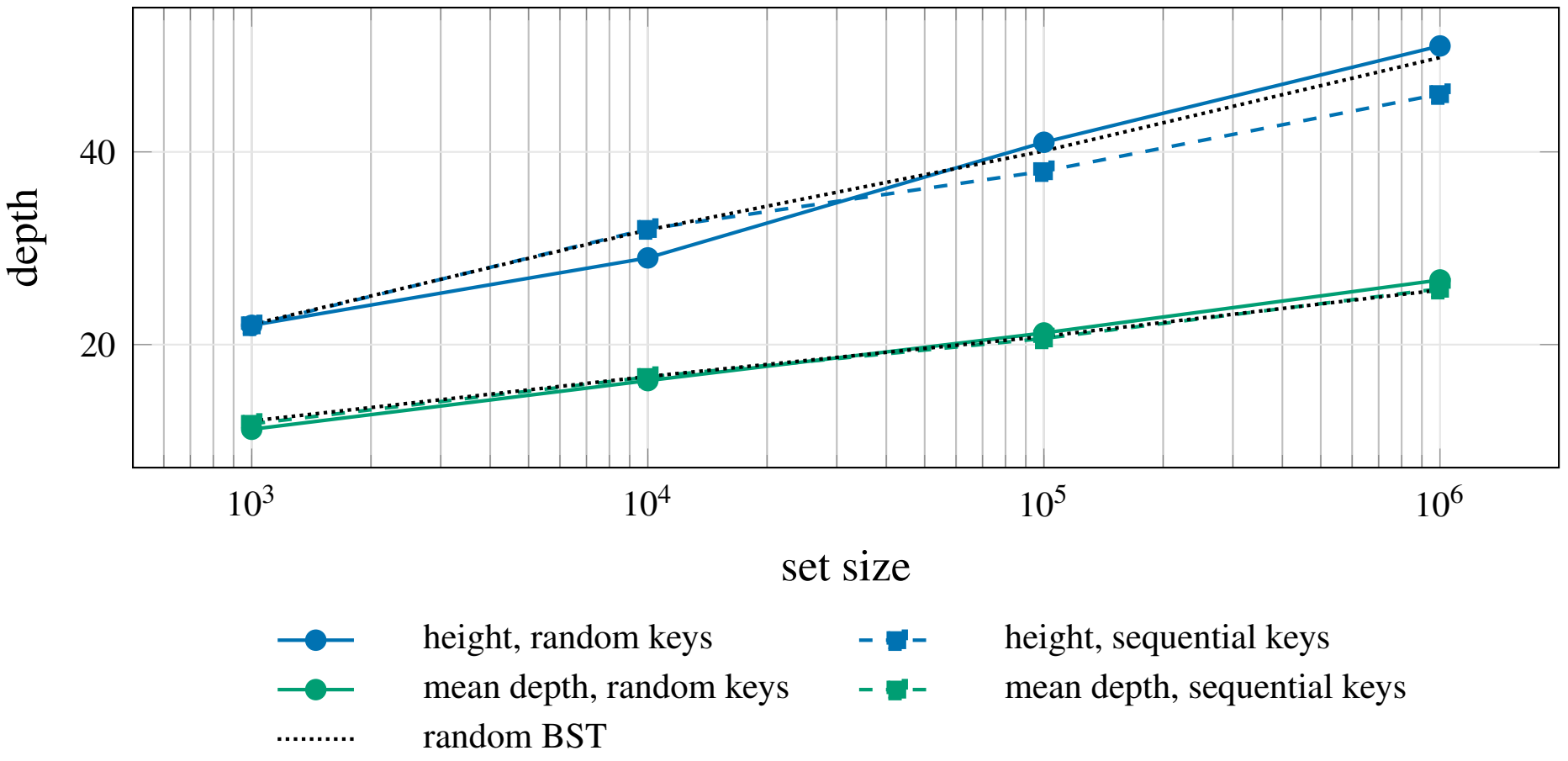
\begin{figure}
  \centering
  \begin{tikzpicture}
    \begin{axis}[
        width=0.8\textwidth, height=5.2cm,
        xmode=log, log basis x=10,
        xlabel={set size}, ylabel={depth},
        legend cell align=left, legend columns=2,
        legend style={at={(0.5,-0.30)}, anchor=north,
                      font=\scriptsize, draw=none, column sep=1.2em},
        grid=both, major grid style={black!10},
        tick label style={font=\scriptsize}, label style={font=\small},
      ]
      \addplot [treesetcolor, mark=*, thick]
        table [x=n, y=randomHeight] {data/fig-depth.csv};
      \addplot [treesetcolor, mark=square*, dashed, thick]
        table [x=n, y=seqHeight]    {data/fig-depth.csv};
      \addplot [treesetcolor2, mark=*, thick]
        table [x=n, y=randomAvg]    {data/fig-depth.csv};
      \addplot [treesetcolor2, mark=square*, dashed, thick]
        table [x=n, y=seqAvg]       {data/fig-depth.csv};
      \addplot [black, densely dotted, no markers, thick]
        table [x=n, y=refHeight]    {data/fig-depth.csv};
      \addplot [black, densely dotted, no markers, thick, forget plot]
        table [x=n, y=refAvg]       {data/fig-depth.csv};
      \legend{{height, random keys}, {height, sequential keys},
              {mean depth, random keys}, {mean depth, sequential keys},
              {random BST}}
    \end{axis}
  \end{tikzpicture}
  \caption{
    Height and mean node depth of \lisp{treeset}s
    as compared to random BSTs.
    Both values track random BSTs closely
    with both random and sequential keys.
  }
  \label{fig:depth}
\end{figure}

We also tested the assumption of Section~\ref{sec:treaps},
that hashes behave like random priorities.
To do so, we compared the height and the mean node depth
against true random BSTs.
Figure~\ref{fig:depth} shows that \lisp{treeset}s
track random BSTs in both metrics.

Finally, we record the portion of time a \lisp{treeset} \lisp{insert}
operation spends on hashing.
Recall that this is the \emph{only} operation that hashes;
all other operations read the cached hashes stored in the tree nodes.
We found that, given a 10,000 element
\lisp{treeset} of random unsigned \lisp{fixnum}s,
\lisp{insert} spent an average of 11.2\% on hashing.
This ratio will of course increase with the size of the element
(hashing walks over the entire structure)
and decrease with the size of the set
(\lisp{insert} will on average need to descend further down the tree,
but the cost of hashing does not change).
Overall, the cost of hashing is typically low
and the current hash function is not a common bottleneck.
However, we may wish to revisit the algorithm
if there is demand for \lisp{treeset}s over large elements.
As mentioned in Section~\ref{sec:impl-hash},
replacing the hash function would not break the proofs,
and downstream users should not be affected unless
they break the presented abstraction.

These experiments were run on an i7-12700K CPU under the performance governor.
The ACL2 image was built with SBCL version 2.5.8.

%% file: related.tex
\section{Related Work}
\label{sec:related}

Within the ACL2 community, several libraries have been developed
around data structures with unique representations.
The \lisp{osets} library inspired the \lisp{omaps} library
as well as \lisp{obags}~\citeman{OBAG____OBAGS}{obags}
for finite multi-sets (or finite bags).
Similar to \lisp{omaps}, the \lisp{misc/records}
library~\citeman{ACL2____MISC_F2RECORDS}{misc/records}~\cite{kaufmann-sumners-records}
defines \lisp{alist}s such that keys are ordered by \lisp{<<},
but with the additional constraint that keys are not mapped
to the default value \lisp{nil}.

There have also been multiple formalizations of finite set theory
which are not based on uniquely represented data structures.
Bevier introduced a set equivalence to view unordered lists
as finite sets~\citecode{books/data-structures/set-theory.lisp}{set-theory}.
The standard lists library~\citeman{ACL2____STD_F2LISTS}{std/lists}
takes the same approach.
Moore likewise uses an unordered list representation,
extended with a tagging mechanism to distinguish non-set lists
\cite{moore-finite-set-theory}.

On the verification of treaps in general,
we are unaware of any other work within ACL2.
Treaps have been verified
in Isabelle/HOL \cite{eberl-haslbeck-nipkow-treaps,afp-treaps}.
Their formalization proves uniqueness,
but it does not have certain operations such as deletion.

The use of a treap to obtain unique representation,
and in particular with a hash-based heap ordering,
is not novel.
Blelloch and Golovin demonstrated that a perfect hash function
could be used for the heap order of a treap
to establish strong history independence \cite{blelloch-golovin-shi}.

Other attempts have been made to verify efficient, unique sets and/or maps.
Appel and Leroy verify efficient binary tries
and verify their uniqueness,
although the domains of their maps
are limited to positive integers \cite{appel-leroy-tries}.
To use other types, one must provide an encoding
via an injective map.

%% file: conclusion.tex
\section{Conclusion}
\label{sec:conclusion}

\lisp{treeset} is a new ACL2 library for ordered finite sets.
It is inspired by the \lisp{osets} library
and keeps the essential focus on a unique representation,
but uses a more efficient data structure to allow
scaling to larger sets.
Furthermore, we develop iterator objects over \lisp{treeset}s
which allow straightforward bidirectional traversal
without breaking the abstraction.
We also introduce the closely related \lisp{treemap} library,
generalizing from finite sets to finite maps.

There are many avenues of future work.
Within the \lisp{treeset} and \lisp{treemap} libraries,
we may wish to further optimize the core operations,
as well as introduce new operations,
especially with regard to iterators.
For instance, the \lisp{treeset} \lisp{in} operator
could have an analogue which produces an iterator
at that position within the set.

There is also significant opportunity to build
efficient and unique data structures
for other sorts of objects.
It would be straightforward to model finite multi-sets
as \lisp{treemap}s to positive numbers.
We might also explore a possible graph library
built on the set and map primitives.
An adjacency-list representation could easily be introduced
as a \lisp{treemap} of nodes to the \lisp{treeset} of connected nodes.
With a well-formedness condition
(that nodes which appear in any set must be bound under the map),
such graphs would inherit a unique representation.

The \lisp{treeset} and \lisp{treemap} libraries
are available in the community books under
\bookslink{books/kestrel/data/treeset}
and \bookslink{books/kestrel/data/treemap}.